\documentclass[twocolumn,showpacs,preprintnumbers,amsmath,amssymb]{revtex4}
\usepackage{amsmath}
\usepackage{amssymb}
\usepackage{graphicx}
\usepackage{bm}
\usepackage{epstopdf}
\usepackage{slashed}
\usepackage{color}
\usepackage{hyperref}
\usepackage{tikz}
\usepackage[normalem]{ulem}

\begin{document}

\title{Atomic effects in Carroll-Field-Jackiw Lorentz-violating electrodynamics}

\author{David M. Soares}
\email{dm.soares@unesp.br}
\affiliation{Departamento de Física, Universidade Estadual Paulista ``Julio de Mesquita Filho'', Av. Ariberto Pereira da Cunha, 333 - Portal das Colinas, 12516-410, Guaratinguetá-SP, Brazil}

\author{L. H. C. Borges}
\email{luizhenrique.borges@ufla.br}

\affiliation{Departamento de Física, Universidade Federal de Lavras,
Caixa Postal 3037, 37200-900 Lavras-MG, Brazil}

\author{L. C. T. Brito}
\email{lcbrito@ufla.br}

\affiliation{Departamento de Física, Universidade Federal de Lavras,
Caixa Postal 3037, 37200-900 Lavras-MG, Brazil}

\author{F.A. Barone}
\email{fbarone@unifei.edu.br}
\affiliation{IFQ - Universidade Federal de Itajub\'a, Av. BPS 1303, Pinheirinho, Caixa Postal 50, 37500-903, Itajub\'a, MG, Brazil}

\begin{abstract}
We investigate novel atomic effects in the ground state of the hydrogen atom within the CPT-odd electromagnetic sector of the Standard Model Extension (SME), governed by Carroll-Field-Jackiw (CFJ) electrodynamics, where Lorentz violation is induced by the background vector $(k_{AF})_\mu$. Treating this background vector perturbatively up to second order, we employ standard Rayleigh--Schr\"odinger perturbation theory to compute corrections to the ground-state energy. The induced electric quadrupole moment is then obtained analytically through the Dalgarno--Lewis method. By considering the complete spectral resolution of the Coulomb problem, including both bound and continuum states, we show that the continuum sector provides the dominant contribution to the quadrupole moment and that the full spectral result agrees with the analytic expression. Based on this induced quadrupole moment, we derive the interaction energy and force between two hydrogen atoms in their ground state. Furthermore, the emergence of a torque in the two-atom system is predicted, and an order-of-magnitude estimate for this effect is provided. The results can be applied in a wide range of situations, from the modeling of anisotropic materials in condensed matter physics to theories beyond the Standard Model in fundamental physics.
\end{abstract}

\maketitle

\section{Introduction}
\label{I}

Theories with Lorentz violation have been extensively investigated in the literature due to their potential to reveal insights into new physics at the Planck scale. These studies have been carried out primarily within the framework of the Standard Model Extension (SME) \citep{SME1,SME2,SME3}. In particular, the electromagnetic sector of the SME is composed of CPT-even and CPT-odd parts. The CPT-odd part is described by Carroll-Field-Jackiw (CFJ) electrodynamics, where an additional term is introduced in the Maxwell Lagrangian, namely 
$\sim \epsilon^{\mu\nu\alpha\beta}\left(k_{AF}\right)_{\mu} A_{\nu} F_{\alpha\beta}$, with $\left(k_{AF}\right)^{\mu}$ denoting the background vector responsible for Lorentz-symmetry breaking \citep{CFJ1}. 
The search for Lorentz-violating effects in this framework has been widely explored in the literature, in contexts such as classical electrodynamics \citep{CL1,CL2,CL3,CL4,CL5,CL6,CL7,CL8}, quantum electrodynamics (QED) \citep{QED1,QED2}, radiative corrections \citep{R3,R4,R5}, topological defects \citep{TP1,TP2}, supersymmetry \citep{SY1}, among many others. 

The CPT-even part is obtained by adding to the Maxwell Lagrangian the term 
$\sim\left(K_{F}\right)^{\mu\nu\alpha\beta}F_{\mu\nu}F_{\alpha\beta}$, where the background tensor $\left(K_{F}\right)^{\mu\nu\alpha\beta}$ contains 19 independent coefficients, of which 10 are birefringent and 9 are non-birefringent \citep{Ce0}. Several studies involving this sector have been performed, for instance in \citep{Ce1,Ce2,Ce6,Ce7,Ce8,Ce9,Ce10,Ce11,Ce13}. 

The search for Lorentz-violation signals has also been pursued in the context of atomic physics \citep{atm1,atm2,atm3,atm4,atm5,atm6,atm7,atm8,atm9,atm10,atm11,atm12,atm13,atm14,atm15,atm16}. In particular, Ref. \citep{atm13} investigated atomic effects in the CPT-even sector of the SME, where it was shown that Lorentz violation induces an electric quadrupole moment in the hydrogen atom ground state, giving rise to an atomic interaction between two such atoms. However, such an analysis has not yet been performed in the CPT-odd sector of the SME. This type of study may be of interest for uncovering physical phenomena that could emerge in this sector. Moreover, studies involving CFJ electrodynamics remain of significant interest in the literature.

From an experimental point of view, atomic systems provide highly sensitive probes of possible violations of Lorentz invariance because their transition frequencies can be measured with extremely high precision. In general, Lorentz-violating background fields may produce small shifts or anisotropies in atomic energy levels. Experimental searches are therefore commonly based on precision spectroscopy and clock-comparison measurements, in which transition frequencies associated with different atomic states, different orientations of the quantization axis, or different atomic species are compared over time \cite{atm6,Hohensee2013,Pruttivarasin2015}. A particularly important signature is a periodic variation of the measured frequencies as the orientation of the laboratory changes with respect to a preferred background direction due to the Earth's rotation. Such effects can appear as characteristic sidereal modulations and can be distinguished from conventional systematic effects through long-term measurements. High-precision experiments involving atomic clocks, radio-frequency spectroscopy, and trapped ions have employed these strategies to search for Lorentz-violating effects and to establish stringent bounds on the corresponding coefficients \cite{Hohensee2013,Pruttivarasin2015}. These experimental techniques illustrate how the Lorentz-violating effects predicted in atomic systems can, in principle, be tested through precision measurements of energy-level shifts and their possible directional or time-dependent signatures.

Beyond its original role in high-energy physics as a paradigmatic framework for Lorentz- and CPT-violating electrodynamics within the Standard-Model Extension (SME) \cite{CFJ1}, the Carroll-Field-Jackiw (CFJ) Chern-Simons-like term, $\sim\epsilon^{\mu\nu\alpha\beta}(k_{AF})_{\mu}A_{\nu}F_{\alpha\beta}$, has also attracted considerable interest in condensed matter, photonics, and atomic physics. In low-energy quantum systems, the background vector $(k_{AF})_{\mu}$ may emerge effectively from the collective behavior of structured quantum media rather than from fundamental spacetime symmetry breaking. In particular, the spatial component ${\bf k}_{AF}$ can be associated with the momentum-space separation of Weyl nodes in Weyl semimetals, leading to anomalous Hall responses, chiral electromagnetic transport, and topological electromagnetic effects \cite{WanPRB2011,ZyuzinPRB2012,GrushinPRD2012}. Moreover, the CFJ term is closely related to axion electrodynamics through the spacetime dependence of the axion field $\theta(x)$, whose topological coupling $\theta {\bf E}\cdot{\bf B}$ governs the magnetoelectric response of three-dimensional topological insulators and related quantum materials \cite{WilczekPRL1987,QiPRB2008}. Such effective Chern-Simons-like electromagnetic actions also arise naturally in topological photonic systems and engineered quantum media exhibiting synthetic gauge structures \cite{GoldmanRPP2014,OzawaRMP2019}. Within this perspective, Lorentz-violating electrodynamics provides an effective theoretical framework for describing emergent topological electromagnetic phenomena in condensed matter and atomic systems, while simultaneously offering experimentally controllable platforms for the analogue simulation of high-energy field-theoretic effects.

In this work, within the framework of CFJ electrodynamics, we investigate atomic effects in the ground state of the hydrogen atom, analyzing them perturbatively up to second order in the background vector. Specifically, in Sec.~\ref{II} we describe the model. In Sec.~\ref{III}, using standard Rayleigh-Schr\"odinger perturbation theory, we compute corrections to the ground-state energy and wave function, including the role of both bound and continuum states in the complete spectral decomposition. In Sec.~\ref{IV}, we obtain the induced quadrupole moment in the ground state due to Lorentz-symmetry breaking through the Dalgarno--Lewis method, and compare it with the result inferred from the complete spectral analysis. In Sec.~\ref{V}, based on this quadrupole moment, we calculate the interaction energy and force between two ground-state atoms. We also show the appearance of a torque in the two-atom system and provide an order of magnitude estimate for this effect. Finally, Sec.~\ref{VI} is devoted to our conclusions.

Throughout the paper, we work in a (3 + 1) Minkowski space-time with metric $\eta^{\mu\nu}=\left(1,-1,-1,-1\right)$.


\section{The model}
\label{II}

The CFJ model, which lies within the CPT-odd electromagnetic sector of the minimal SME, is described by the following Lagrangian density
\citep{SME3,CFJ1}, 
\begin{eqnarray}
{\cal L}&=&-\frac{1}{4}F_{\mu\nu}F^{\mu\nu}-\frac{1}{2\gamma}\left(\partial_{\mu}A^{\mu}\right)^{2}+\frac{1}{2}\epsilon^{\mu\nu\alpha\beta}\left(k_{AF}\right)_{\mu}A_{\nu}F_{\alpha\beta}\nonumber\\
&
&-J^{\mu}A_{\mu}\ ,\label{lagEm}
\end{eqnarray}
where $A^{\mu}$ is the electromagnetic field, $F^{\mu\nu}=\partial^{\mu}A^{\nu}-\partial^{\nu}A^{\mu}$
stands for the field strength, $J^{\mu}$ is an external source  and $\gamma$ is a gauge fixing parameter. 
The constant background vector $\left(k_{AF}\right)^{\mu}$ represents the parameter responsible for Lorentz symmetry breaking. It has mass dimension one and is assumed to be a very small quantity \cite{date}.

As shown in Ref. \cite{CL1}, the interaction energy between two stationary point-like charges of opposite sign, $q$ and $-q$, up to second order in the background vector, is given by
\begin{equation}
E\cong-\frac{q^{2}}{4\pi r}\left[1+\frac{r^{2}}{2}\left(3\left({\bf {k}}_{AF}\right)^{2}-\frac{\left[\left({\bf {k}}_{AF}\right)\cdot{\bf {r}}\right]^{2}}{r^{2}}\right)\right]\ .\label{Ener6EM}
\end{equation}
where ${\bf r}$ stands for the distance vector from the positive charge to the negative one, and $r=\mid {\bf {r}}\mid$. 

It is worth noting that the temporal component of the Lorentz-violating  background vector in Eq. (\ref{Ener6EM}) is not assumed to vanish. As shown in Ref. \cite{CL1}, the absence of $(k_{AF})^{0}$ from the perturbative result up to second order arises naturally from the calculation and does not rely on any restriction imposed on the background vector. Therefore, throughout our analysis, $(k_{AF})^{\mu}$ is treated as a general four-vector, with no 
constraint imposed on its temporal component.

If one define the electric charge 
\begin{equation}
e=\frac{q}{\sqrt{4\pi}} \ ,
\end{equation}
and take a coordinates system where ${\bf {k}}_{AF}$ lies along the $z$-axis and the positive charge placed at the origin, we have
\begin{eqnarray}
\label{EnerIEM2}
E\cong -\frac{e^{2}}{r}-\frac{3e^{2}\left({\bf {k}}_{AF}\right)^{2}}{2}r+\frac{e^{2}\left({\bf {k}}_{AF}\right)^{2}\cos^{2}\theta}{2}r \ ,
\end{eqnarray}
where $\theta$ is the polar angle in spherical coordinates, defined as the angle between the vector $\mathbf{r}$ and the background vector ${\mathbf{k}}_{AF}$. The first term in (\ref{EnerIEM2}) corresponds to the Coulomb interaction, while the second and third terms represent corrections up to second order in the background vector $\left( k_{AF} \right)^{\mu}$.

Within the quantum framework, the interaction between two opposite charges in the context of the proposed model is determined by the Hamiltonian
\begin{eqnarray}
\label{HIN}
H=H_{0}+\Delta H_{a}+ \Delta H_{b}\ ,
\end{eqnarray}
where
\begin{eqnarray}
\label{HInp}
H_{0}=\frac{P^{2}}{2\mu}-\frac{e^{2}}{r}
\end{eqnarray}
is the usual Hamiltonian of a Hydrogen atom, wherein $P$ is the momentum operator, $\mu$ stands for mass of the particle \cite{Zettili,Cohen}) and 
\begin{eqnarray}
\label{HI}
\Delta H_{a}=-\frac{3e^{2}\left({\bf {k}}_{AF}\right)^{2}}{2}r \ , \ \Delta H_{b}=\frac{e^{2}\left({\bf {k}}_{AF}\right)^{2}\cos^{2}\theta}{2}r \ ,
\end{eqnarray}
are small perturbative stationary corrections up to second order in the background vector.

Our aim is to identify the most significant contributions arising from the Lorentz symmetry breaking term in model (\ref{lagEm}). For this purpose, we adopt the non-relativistic hydrogen atom as the unperturbed system. This choice is justified by the fact that relativistic effects are much smaller than the non-relativistic ones, and including them here would merely yield Lorentz symmetry breaking corrections to the fine structure, hyperfine structure, and the Lamb shift. Nevertheless, it is important to emphasize that these structures themselves correspond to higher-order contributions when compared to the effects introduced by the Lorentz symmetry breaking terms.

\section{Ground state corrections}
\label{III}

The eigenvalues and eigenstates of the unperturbed Hamiltonian (\ref{HInp}) are well established from the standard analysis of the hydrogen atom~\cite{Zettili,Cohen}. Using the quantum numbers $n$, $l$, and $m$ (representing the principal, angular, and azimuthal quantum numbers, respectively), and defining the Bohr radius as $a_0 = \hbar^{2}/(\mu e^{2})$, the non-perturbed energy levels are given by
\begin{equation}
\label{energiasnp}
E^{(0)}_{n}=\frac{E^{(0)}_{1}}{n^{2}} \ ,
\end{equation}
where we define the ground-state energy as
\begin{eqnarray}
\label{EH}
E^{(0)}_{1} = -\frac{e^{2}}{2a_{0}} \, .
\end{eqnarray}

We will employ the standard bra-ket notation, denoting a generic unperturbed state by $|n, l, m \rangle$, with its corresponding representation in the position basis $| \mathbf{r} \rangle$ given by
\begin{equation}
\label{zxc1}
\langle \mathbf{r} | n, l, m \rangle = R_{nl}(r) Y_{l}^{m}(\theta, \phi) \, ,
\end{equation}
where $R_{nl}(r)$ represents the radial function of the hydrogen atom, and $Y_{l}^{m}(\theta, \phi)$ denotes the spherical harmonics~\cite{Zettili}.

We will treat the effects of the correction (\ref{HI}) within the framework of perturbation theory. Since the ground state is non-degenerate, its leading-order correction due to the perturbing Hamiltonian reads \cite{Sakurai}
\begin{eqnarray}
\label{CE}
E^{(1)}_{1}= \left\langle 1,0,0\right|\left(\Delta H_{a}+ \Delta H_{b}\right)\left|1,0,0\right\rangle \ .
\end{eqnarray}

Using (\ref{zxc1}) and (\ref{HI}), we obtain
\begin{eqnarray}
\label{CEI}
&&\left\langle 1,0,0\right|\Delta  H_{a}\left|1,0,0\right\rangle=-\frac{3e^{2}\left({\bf {k}}_{AF}\right)^{2}}{2}\int^{\infty}_{0}dr \ r^{3} \nonumber\\ 
&
&\times R_{10}(r)R_{10}(r)
\int^{2\pi}_{0}d\phi\int^{\pi}_{0}d\theta\sin\theta \nonumber\\ 
&
&\times[Y^{0}_{0}(\theta,\phi)]^{*}Y^{0}_{0}(\theta,\phi) \ , \\
&&\left\langle 1,0,0\right|\Delta  H_{b}\left|1,0,0\right\rangle=\frac{e^{2}\left({\bf {k}}_{AF}\right)^{2}}{2}\int^{\infty}_{0}dr \ r^{3} \nonumber\\ 
&
&\times R_{10}(r)R_{10}(r)
\int^{2\pi}_{0}d\phi\int^{\pi}_{0}d\theta\sin\theta\cos^{2}\theta \nonumber\\ 
&
&\times[Y^{0}_{0}(\theta,\phi)]^{*}Y^{0}_{0}(\theta,\phi) \ .
\end{eqnarray}

Now, using the fact that \cite{Arfken}
\begin{eqnarray}
\label{EHI}
R_{10}(r)=2a_{0}^{-3/2}\exp(-r/a_{0}),\cr\cr
Y^{0}_{0}(\theta,\phi)=\frac{1}{\sqrt{4\pi}},\cr\cr
\int^{\infty}_{0}dr \ r^{n}\exp(-\alpha r)=\frac{n!}{\alpha^{n+1}} \ ,
\end{eqnarray}
we arrive at
\begin{eqnarray}
\label{EHI2}
E_{1}&=&E^{(0)}_{1}+E^{(1)}_{1}\cr\cr
&=&E^{(0)}_{1}\left(1+4\left(a_{0}\right)^{2}\left({\bf {k}}_{AF}\right)^{2}\right) \ ,
\end{eqnarray}
which is the energy of the ground state, $n = 1$, of the hydrogen atom at first order in perturbation theory, up to second order in the background vector.

The experimental value for the ground state energy of the Hydrogen atom is $E_{1(exp)}^{(0)}=-13.598434599702$ eV with an uncertainty given by $\delta E_{1(exp)}=1.2\times10^{-11}$ eV \cite{measure}. Considering that Lorentz violation imposed by the background vector is fully contained in this experimental uncertainty, from the second term on the right hand side of the expression (\ref{EHI2}) we can make an overestimation for the parameter ${\bf {k}}_{AF}$, as follows
\begin{equation} 
\begin{aligned}
    \label{estimativa}   
\mid{\bf {k}}_{AF}\mid &\cong\frac{1}{a_{0}}\left(\frac{\delta E_{1(exp)}}{4\mid E_{1(exp)}^{(0)}\mid}\right)^{1/2}\\&\sim 1.8\times10^{-12} {\text{GeV}}\ ,
\end{aligned}
\end{equation}
which is a very small quantity. 
This Lorentz-violation parameter is most tightly constrained by astrophysical  test data, with an estimated magnitude of $\mid{\bf {k}}_{AF}\mid \sim 10^{-42}\ \mathrm{GeV}$ \cite{CFJ1}.

At this point, it is important to emphasize that the complete first-order correction to the ground-state wave function is obtained from the full spectral resolution of the Coulomb problem, involving both bound and continuum states \cite{Landau}. Accordingly, we write
\begin{equation}
|1,0,0\rangle^{(1)}
=
|1,0,0\rangle^{(1)}_{\mathrm{b}}
+
|1,0,0\rangle^{(1)}_{\mathrm{c}} \, ,
\end{equation}
where $|1,0,0\rangle^{(1)}_{\mathrm{b}}$ and $|1,0,0\rangle^{(1)}_{\mathrm{c}}$ denote the contributions from the bound-state and continuum sectors, respectively.

The bound-state contribution to the first-order correction of the ground state reads ~\cite{Sakurai}
\begin{equation}
\begin{aligned}
\label{psi1bound}
    |1,0,0\rangle^{(1)}_{\mathrm{b}}
=&
\sum_{n\neq 1}\sum_{l,m}
\frac{\langle n,l,m|(\Delta H_a+\Delta H_b)|1,0,0\rangle}
{E_1^{(0)}-E_n^{(0)}}
\\&\times\,|n,l,m\rangle \, .
\end{aligned}
\end{equation}

The continuum contribution is analogously written as 
\begin{equation}
\begin{aligned}
    |1,0,0\rangle^{(1)}_{\mathrm{c}}
=&
\sum_{l,m}\int_{0}^{\infty} dp \,
\frac{\langle p,l,m|(\Delta H_a+\Delta H_b)|1,0,0\rangle}
{E_1^{(0)}-E_p^{(0)}}
\\&\times\,|p,l,m\rangle \, ,\label{cont1}
\end{aligned}
\end{equation}
where
\begin{equation}
E_p^{(0)}=\frac{p^2}{2\mu}
\end{equation}
is the continuum energy.

For momentum-normalized Coulomb continuum states, we take
\begin{equation}
\langle p,l,m|p',l',m'\rangle
=
\delta(p-p')\,\delta_{ll'}\,\delta_{mm'} \, .
\end{equation}
Their position-space representation is written as
\begin{equation}
\langle \mathbf r|p,l,m\rangle
=
R_{pl}(r)\,Y_l^m(\theta,\phi) \, ,\label{cont2}
\end{equation}
where the radial function is
\begin{equation}
R_{pl}(r)
=
\sqrt{\frac{2}{\pi}}\,
\frac{F_l(\eta,pr)}{r} \, ,\label{cont3}
\end{equation}
with
\begin{equation}
\eta=-\frac{1}{a_0p} \, .
\end{equation}
Here, $F_l(\eta,\rho)$ denotes the regular Coulomb wave function \cite{Landau}. An explicit representation for this function is given in Appendix~A.

To proceed, we first evaluate the matrix elements entering the bound-state contribution in Eq.~(\ref{psi1bound}). By using the coordinate-space representation in Eq.~(\ref{zxc1}) together with the perturbation in Eq.~(\ref{HI}), we obtain
\begin{eqnarray}
\label{WHI2}
&& \!\left\langle n,l,m\right|\Delta H_{a}\left|1,0,0\right\rangle=-\frac{3e^{2}\left({\bf {k}}_{AF}\right)^{2}}{2}\int^{\infty}_{0}dr\ r^{3}\nonumber\\
&
&\times R_{nl}(r)R_{10}(r)
\int^{2\pi}_{0}d\phi\int^{\pi}_{0}d\theta\sin\theta\nonumber\\
&
&\times[Y^{m}_{l}(\theta,\phi)]^{*}Y^{0}_{0}(\theta,\phi) \ ,\\
&& \!\left\langle n,l,m\right|\Delta H_{b}\left|1,0,0\right\rangle=\frac{e^{2}\left({\bf {k}}_{AF}\right)^{2}}{2}\int^{\infty}_{0}dr\ r^{3}\nonumber\\
&
&\times R_{nl}(r)R_{10}(r)
\int^{2\pi}_{0}d\phi\int^{\pi}_{0}d\theta\sin\theta\cos^{2}\theta\nonumber\\
&
&\times[Y^{m}_{l}(\theta,\phi)]^{*}Y^{0}_{0}(\theta,\phi) \ .
\end{eqnarray}

Now, by using the following relations \cite{Arfken}
\begin{eqnarray}
\label{SH}
Y^{m}_{l}(\theta,\phi)=(-1)^{m}\sqrt{\left(\frac{2l+1}{4\pi}\right)\frac{(l-m)!}{(l+m)!}}\cr\cr
\times P^{m}_{l}(\cos\theta)\exp(im\phi) \ ,
\end{eqnarray}
\begin{equation}
\int^{2\pi}_{0}d\phi\exp(-im\phi)=2\pi\delta_{m0} \ ,
\end{equation}
\begin{eqnarray}
\label{RL}
\int^{\pi}_{0}d\theta P^{m}_{p}(\cos\theta)P^{m}_{q}(\cos\theta)\sin\theta=\frac{2\delta_{pq}}{2q+1}\frac{(q+m)!}{(q-m)!},\\
\cos^{2}\theta=\frac{2}{3}P^{0}_{2}(\cos\theta)+\frac{1}{3}P^{0}_{0}(\cos\theta)\ ,
\end{eqnarray} 
where $P^{m}_{l}(\cos\theta)$ stands for the associated Legendre functions and $\delta_{m0}$ is the Kronecker delta, we arrive at
\begin{eqnarray}
\label{WHI5}
\left|1,0,0\right\rangle^{(1)}_{\mathrm{b}}=\frac{e^{2}\left({\bf {k}}_{AF}\right)^{2}}{2}\sum_{n\not=1}\frac{1}{E^{(0)}_{1}-E^{(0)}_{n}}\cr\cr
\times\Biggl[\frac{2\sqrt{5}}{15}\left(\int^{\infty}_{0}dr \ r^{3}R_{n2}(r)R_{10}(r)\right)\left|n,2,0\right\rangle\cr\cr
-\frac{4}{3}\left(\int^{\infty}_{0}dr \ r^{3}R_{n0}(r)R_{10}(r)\right)\left|n,0,0\right\rangle\Biggr]\ .
\end{eqnarray}

To evaluate the radial integrals in (\ref{WHI5}), we need to employ the expansions \cite{Arfken}
\begin{eqnarray}
\label{RFH}
R_{nl}(r)=\left[\frac{\alpha^{3}(n-l-1)!}{2n(n+l)!}\right]^{1/2}\cr\cr
\times\exp\left(-\frac{\alpha r}{2}\right)\left(\alpha r\right)^{l}L^{2l+1}_{n-l-1}\left(\alpha r\right) \ ,
\end{eqnarray}
\begin{eqnarray}
\label{LGF}
L^{k}_{q}\left(x\right)=\sum^{q}_{s=0}(-1)^{s}\frac{(q+k)!}{(q-s)!(k+s)!s!}x^{s} \ ; \ k>-1\ ,
\end{eqnarray}
where $\alpha=2/na_{0}$ and $L^{k}_{q}\left(x\right)$ are the associated Laguerre functions.

By inserting Eqs. (\ref{RFH}) and (\ref{LGF}) into the radial integrals in Eq. (\ref{WHI5}) 
and applying the explicit expression of $R_{10}(r)$ given in the first Eq. (\ref{EHI}), we obtain the lowest order correction to the ground state energy,
\begin{eqnarray}
\label{WHI6}
&\left|1,0,0\right\rangle^{(1)}_{\mathrm{b}}&=\frac{8}{3}\left(a_{0}\right)^{2}\left({\bf {k}}_{AF}\right)^{2}\Biggl[\frac{4}{\sqrt{5}}\sum^{\infty}_{n=3}\sum^{n-3}_{t=0}C_{1}\left(n,t\right)\nonumber\\
&
&\times\left|n,2,0\right\rangle
-\sum^{\infty}_{n=2}\sum^{n-1}_{s=0}C_{2}\left(n,s\right)\left|n,0,0\right\rangle\Biggr]  ,
\end{eqnarray}
where
\begin{eqnarray}
\label{C1C2}
C_{1}\left(n,t\right)&=&
\frac{(-1)^t2^t\,n^4\sqrt{(n-3)!(n+2)!}}
{(1-n^2)(n+1)^{t+6}\,t!\,(n-3-t)!}\ ;  \nonumber\\   
&
& n\geq 3 \ , \nonumber\\
C_{2}\left(n,s\right)&=&\frac{(-1)^s2^s(s+2)(s+3)\,n^{7/2}n!}
{(1-n^2)(n+1)^{s+4}\,s!\,(n-1-s)!}\ ; \nonumber\\ 
&
& n\geq 2 \ , 
\end{eqnarray}
where we have used the fact that
\begin{eqnarray}
\label{e1eod}    
\frac{1}{E^{(0)}_{1}-E^{(0)}_{n\not=1}}=\frac{2a_{0}n^{2}}{e^{2}(1-n^{2})} \ .
\end{eqnarray}

It is worth emphasizing that the series containing $C_{1}(n,t)$ and $C_{2}(n,s)$ in \eqref{C1C2} are convergent. Therefore, the bound-state contribution to the first-order correction is well defined.

Turning now to the continuum sector, the same angular selection rules obtained from Eqs.~\eqref{WHI2}, \eqref{SH}, and \eqref{RL} remain valid. Hence, only the channels $(l,m)=(0,0)$ and $(l,m)=(2,0)$ contribute. Repeating the steps leading to Eq.~\eqref{WHI5}, but replacing the discrete states $|n,l,m\rangle$ by the continuum states $|p,l,m\rangle$, we obtain
\begin{eqnarray}
\label{WHI7}
&&|1,0,0\rangle^{(1)}_{\mathrm{c}}
=
\frac{e^{2}\left({\bf {k}}_{AF}\right)^{2}}{2}
\int_{0}^{\infty}dp\,
\frac{1}{E^{(0)}_{1}-E^{(0)}_{p}}\nonumber\\ &&\times 
\Biggl[
\frac{2\sqrt{5}}{15}\,
{\cal R}_{2}(p)\,
|p,2,0\rangle
-\frac{4}{3}\,
{\cal R}_{0}(p)\,
|p,0,0\rangle
\Biggr]\ ,
\end{eqnarray}
where we have defined
\begin{equation}
\label{contRadial}
{\cal R}_{l}(p)=\int_{0}^{\infty}dr\,r^{3}R_{pl}(r)R_{10}(r)\ .
\qquad l=0,2\ .
\end{equation}
Unlike the bound-state sector, the radial integrals in \eqref{contRadial} do not reduce to finite sums, so the continuum contribution will be kept in this integral form. This representation will be employed in Sec.~\ref{IV} to evaluate the continuum contribution to the induced quadrupole moment.

Collecting both sectors, the first-order corrected ground state reads
\begin{eqnarray}
\label{EFUN}
|{\bf {k}}_{AF}\rangle
=
|1,0,0\rangle
+
|1,0,0\rangle^{(1)}_{\mathrm{b}}
+
|1,0,0\rangle^{(1)}_{\mathrm{c}}\ ,
\end{eqnarray}
or, equivalently,
\begin{eqnarray}
\label{EFUN2}
\left|{\bf {k}}_{AF}\right\rangle=\left|1,0,0\right\rangle+\left|1,0,0\right\rangle^{1} \ .
\end{eqnarray}

\section{Induced dipole and quadrupole moments }
\label{IV}

In order to analyze the anisotropies introduced by Lorentz symmetry breaking on the ground state of the Hydrogen atom, we shall examine whether this state exhibits an induced dipole or quadrupole moment. 

The dipole moment operator is defined as \cite{Cohen} 
\begin{equation}
\label{dipole}
{\bf D}=e{\bf R} \ , 
\end{equation}
where the position operator is given by ${\bf R}=R_{1}{\hat x}+R_{2}{\hat y}+R_{3}{\hat z}$, with $R_{1}$, $R_{2}$, and $R_{3}$ representing the Cartesian coordinate operators corresponding to $x$, $y$, and $z$, respectively. 

Employing Eqs. (\ref{WHI6}), (\ref{C1C2}), (\ref{EFUN}) and (\ref{dipole}), it can be shown that no induced dipole moment arises in the ground state up to order $\left({\bf {k}}_{AF}\right)^{2}$, 
\begin{eqnarray}
\label{zxc2}
\langle{\bf {k}}_{AF}|{\bf D}|{\bf {k}}_{AF}\rangle=\ \!\langle1,0,0|e{\bf R}|1,0,0\rangle\cr\cr
+^{1}\!\langle1,0,0|e{\bf R}|1,0,0\rangle+\!\langle1,0,0|e{\bf R}|1,0,0\rangle^{1}=0 \ .
\end{eqnarray}
A similar situation also occurs in the CPT-even electromagnetic sector of the SME \cite{atm13}.

The quadrupole operator reads~\cite{Cohen}
\begin{equation}
\label{QMO}
Q_{ij}=e\left(3R_iR_j-{\bf R}^2\delta_{ij}\right)\, .
\end{equation}
Its expectation value in the corrected ground state can be written as
\begin{eqnarray}
\label{QMO2}
&&\langle{\bf k}_{AF}|Q_{ij}|{\bf k}_{AF}\rangle
=
\langle1,0,0|Q_{ij}|1,0,0\rangle
\nonumber\\
&&+\langle1,0,0|Q_{ij}|1,0,0\rangle^{(1)}
+{}^{(1)}\!\langle1,0,0|Q_{ij}|1,0,0\rangle \, ,
\end{eqnarray}
where terms of order $\left({\bf k}_{AF}\right)^4$ have again been neglected.

In contrast with the dipole case, the quadrupole operator is able to connect the ground state to the $l=2$, $m=0$ component of the first-order correction. For this reason, a non-vanishing induced quadrupole moment is expected. Although Eq.~\eqref{QMO2} admits a spectral decomposition in terms of the bound and continuum contributions obtained in Sec.~\ref{III}, a more convenient analytic evaluation is provided by the Dalgarno--Lewis method \cite{DalgarnoLewis,Nieto}. We shall employ this method below to obtain the induced quadrupole moment, and later compare the result with the one inferred from the complete spectral analysis.


Using the identity
\begin{equation}
\label{cos2decomp}
\cos^{2}\theta=\frac{1}{3}+\frac{2}{3}P_{2}(\cos\theta)\ ,
\end{equation}
the perturbation in Eq.~\eqref{HI} can be rewritten as
\begin{equation}
\begin{aligned}
    \label{Hdecomp}
\Delta H_{a}+\Delta H_{b}
&=
-\frac{4e^{2}\left({\bf k}_{AF}\right)^{2}}{3}\,r\\
&+
\frac{e^{2}\left({\bf k}_{AF}\right)^{2}}{3}\,rP_{2}(\cos\theta)\ .
\end{aligned}
\end{equation}
For convenience, we define
\begin{equation}
\label{Htildedef}
\Delta\widetilde{H}_{a}:=r,\quad\quad\Delta\widetilde{H}_{b}:=rP_{2}(\cos\theta)\ .
\end{equation}

At this stage, it is convenient to make explicit that the Dalgarno--Lewis method already incorporates the full spectral content of the Coulomb problem. Indeed, the completeness relation reads
\begin{eqnarray}
\label{completeness}
{\bf 1}
&=&
|1,0,0\rangle\langle1,0,0|
+
\sum_{n\neq1}\sum_{l,m}
|n,l,m\rangle\langle n,l,m|
\nonumber\\
&&
+
\sum_{l,m}\int_{0}^{\infty}dp\,
|p,l,m\rangle\langle p,l,m|\ ,
\end{eqnarray}
so that the reduced resolvent at the unperturbed ground-state energy is
\begin{eqnarray}
\label{resolvent}
{\bf G}(E_{1}^{(0)})
&=&
\sum_{n\neq1}\sum_{l,m}
\frac{|n,l,m\rangle\langle n,l,m|}
{E_{1}^{(0)}-E_{n}^{(0)}}
\nonumber\\
&&
+
\sum_{l,m}\int_{0}^{\infty}dp\,
\frac{|p,l,m\rangle\langle p,l,m|}
{E_{1}^{(0)}-E_{p}^{(0)}}\ .
\end{eqnarray}
Therefore, the operator in Eq.~\eqref{resolvent} contains both the bound-state and continuum contributions discussed in Sec.~\ref{III}.

Now, the first term on the right-hand side of Eq.~\eqref{Hdecomp} does not contribute to the induced quadrupole moment. In fact, since $\Delta\widetilde H_a$ is angle independent, the state $\Delta\widetilde H_a|1,0,0\rangle$ contains only components with $l=0$ and $m=0$. Since the reduced resolvent ${\bf G}(E_1^{(0)})$, being a function of the central Hamiltonian $H_0$, preserves the angular quantum numbers, one also has that ${\bf G}(E_1^{(0)})\Delta\widetilde H_a|1,0,0\rangle$ contains only $l=0$, $m=0$ components. Consequently, its contribution to Eq.~\eqref{QMO2} involves matrix elements of the form
\begin{equation}
\langle1,0,0|Q_{ij}\,{\bf G}(E_1^{(0)})\,\Delta\widetilde H_a|1,0,0\rangle=0.
\label{vanishQa}
\end{equation}
Hence, only the term proportional to $\widetilde{H}_{b}$ contributes.

Using Eqs.~\eqref{EFUN}, \eqref{QMO2}, \eqref{Hdecomp}, and \eqref{vanishQa}, and noting that all quantities may be taken real, we obtain
\begin{equation}
\begin{aligned}
    \label{QMO3}
\langle{\bf k}_{AF}|Q_{ij}|{\bf k}_{AF}\rangle
&=
\frac{2e^{2}\left({\bf k}_{AF}\right)^{2}}{3}\\&\times
\langle1,0,0|Q_{ij}\,{\bf G}(E_{1}^{(0)})\,\Delta\widetilde{H}_{b}|1,0,0\rangle\ .
\end{aligned}
\end{equation}

We now introduce the auxiliary state
\begin{equation}
\label{Fdef}
|F\rangle
=
{\bf G}(E_{1}^{(0)})\,\Delta\widetilde{H}_{b}|1,0,0\rangle\ ,
\end{equation}
which satisfies
\begin{equation}
\label{Feq}
\left(E_{1}^{(0)}-H_{0}\right)|F\rangle
=
\Delta\widetilde{H}_{b}|1,0,0\rangle\ ,
\end{equation}
together with the orthogonality condition
\begin{equation}
\label{Forth}
\langle1,0,0|F\rangle=0\ .
\end{equation}
In terms of this state, Eq.~\eqref{QMO3} becomes
\begin{equation}
\label{QMO4}
\langle{\bf k}_{AF}|Q_{ij}|{\bf k}_{AF}\rangle
=
\frac{2e^{2}\left({\bf k}_{AF}\right)^{2}}{3}
\langle1,0,0|Q_{ij}|F\rangle\ .
\end{equation}
Therefore, the problem reduces to solving Eq.~\eqref{Feq} in coordinate space.


In coordinate space, Eq.~\eqref{Feq} reads
\begin{equation}
\label{Feqcoord}
\left(E_{1}^{(0)}-H_{0}\right)F({\bf r})
=
rP_{2}(\cos\theta)\,\psi_{100}({\bf r}) \, ,
\end{equation}
where
\begin{equation}
\psi_{100}({\bf r})
=
\frac{1}{\sqrt{\pi a_{0}^{3}}}\,
e^{-r/a_{0}}
\end{equation}
is the unperturbed ground-state wave function.

Since the source term on the right-hand side of Eq.~\eqref{Feqcoord} is proportional to $P_{2}(\cos\theta)$ and is independent of $\phi$, the auxiliary state must belong to the sector $l=2$, $m=0$. Therefore, we propose the ansatz
\begin{equation}
\label{Fansatz}
F({\bf r})
=
f(r)\,P_{2}(\cos\theta)\,\psi_{100}({\bf r}) \, .
\end{equation}

Using the relation $H_{0}\psi_{100}=E_{1}^{(0)}\psi_{100}$, one finds
\begin{equation}
\begin{aligned}
    \label{identityF}
\left(E_{1}^{(0)}-H_{0}\right)\big[\chi({\bf r})\psi_{100}({\bf r})\big]
&=
\frac{\hbar^{2}}{2\mu}
\left(
\nabla^{2}\chi
-\frac{2}{a_{0}}\frac{\partial\chi}{\partial r}
\right)\\&\times\psi_{100}({\bf r}) \, ,
\end{aligned}
\end{equation}
for an arbitrary function $\chi({\bf r})$. Taking
\[
\chi({\bf r})=f(r)P_{2}(\cos\theta)
\]
and using
\begin{equation}
\begin{aligned}
    \label{laplaceP2}
\nabla^{2}\!\left[f(r)P_{2}(\cos\theta)\right]
&=
\left(
f''(r)+\frac{2}{r}f'(r)-\frac{6}{r^{2}}f(r)
\right)\\&\times P_{2}(\cos\theta) \, ,
\end{aligned}
\end{equation}
Eq.~\eqref{Feqcoord} reduces to the radial equation
\begin{equation}
\label{radialF}
f''(r)
+
\left(\frac{2}{r}-\frac{2}{a_{0}}\right)f'(r)
-
\frac{6}{r^{2}}f(r)
=
\frac{2\mu}{\hbar^{2}}\,r \, .
\end{equation}

Although Eq.~\eqref{radialF} is inhomogeneous, the auxiliary state $|F\rangle$ is defined by the reduced resolvent and must satisfy the corresponding regularity conditions. Since the source term belongs to the sector $l=2$, $m=0$, and there is no normalizable hydrogenic state with $l=2$ at the energy $E_{1}^{(0)}$, any nontrivial homogeneous contribution is inadmissible. Therefore, it is enough to look for a regular particular solution.

A regular solution of Eq.~\eqref{radialF} is obtained with the polynomial ansatz
\begin{equation}
\label{ftrial}
f(r)=Ar^{2} \, .
\end{equation}
Substituting Eq.~\eqref{ftrial} into Eq.~\eqref{radialF}, we obtain
\begin{equation}
\label{fsol}
f(r)=-\frac{r^{2}}{2e^{2}} \, ,
\end{equation}
and therefore
\begin{equation}
\label{Fsol}
F({\bf r})
=
-\frac{r^{2}}{2e^{2}}\,P_{2}(\cos\theta)\,\psi_{100}({\bf r}) \, .
\end{equation}

Finally, Eq.~\eqref{Forth} is automatically satisfied. Indeed, since
\[
P_{2}(\cos\theta)=\sqrt{\frac{4\pi}{5}}\,Y_{2}^{0}(\theta,\phi)
\]
and
\[
Y_{0}^{0}(\theta,\phi)=\frac{1}{\sqrt{4\pi}} \, ,
\]
the overlap $\langle 1,0,0|F\rangle$ vanishes by the orthogonality of the spherical harmonics.


Because the background vector ${\bf k}_{AF}$ defines the $z$ axis, the problem is axially symmetric around this direction. Hence,
\begin{equation}
\langle{\bf k}_{AF}|Q_{ij}|{\bf k}_{AF}\rangle=0
\qquad (i\neq j),
\end{equation}
and
\begin{equation}
\begin{aligned}
    \langle{\bf k}_{AF}|Q_{11}|{\bf k}_{AF}\rangle
&=
\langle{\bf k}_{AF}|Q_{22}|{\bf k}_{AF}\rangle\\
&=
-\frac{1}{2}
\langle{\bf k}_{AF}|Q_{33}|{\bf k}_{AF}\rangle,
\end{aligned}
\end{equation}
since the quadrupole operator is traceless. Therefore, it is sufficient to evaluate the component $Q_{33}$.

Using Eqs.~\eqref{QMO4} and \eqref{Fsol}, together with
\begin{equation}
Q_{33}=e\,r^{2}(3\cos^{2}\theta-1)=2e\,r^{2}P_{2}(\cos\theta)\, ,
\label{Q33op}
\end{equation}
a straightforward evaluation of the angular and radial integrals yields
\begin{equation}
\langle{\bf k}_{AF}|Q_{33}|{\bf k}_{AF}\rangle
=
-3e\,a_{0}^{4}({\bf k}_{AF})^{2}\, .
\label{Q33final}
\end{equation}
Therefore,
\begin{equation}
\begin{aligned}
    \langle{\bf k}_{AF}|Q_{11}|{\bf k}_{AF}\rangle
&=
\langle{\bf k}_{AF}|Q_{22}|{\bf k}_{AF}\rangle\\
&=
\frac{3}{2}e\,a_{0}^{4}({\bf k}_{AF})^{2}\, ,
\label{Q11Q22final}
\end{aligned}
\end{equation}

and the induced quadrupole tensor can be written as
\begin{equation}
\langle{\bf k}_{AF}|\mathbf{Q}|{\bf k}_{AF}\rangle
=
\frac{3}{2}e\,a_{0}^{4}({\bf k}_{AF})^{2}
\,\begin{pmatrix}
    1 \;\;& 0 & \;\;0\\ 0\;\;& 1 & \;\;0 \\ 0\;\; & 0 & -2
\end{pmatrix}.
\label{Qtensorfinal}
\end{equation}

Although the Dalgarno--Lewis method provides the induced quadrupole moment in closed form, it is instructive to compare this result with the explicit spectral decomposition discussed in Sec.~\ref{III}. In particular, we first isolate the contribution coming from the bound-state sector, which corresponds to the discrete sum over hydrogenic states. Accordingly, we write
\begin{equation}
\begin{aligned}
    \label{Q33decomp}
\langle{\bf k}_{AF}|Q_{33}|{\bf k}_{AF}\rangle
&=
\left[\langle{\bf k}_{AF}|Q_{33}|{\bf k}_{AF}\rangle\right]_{\mathrm b}\\
&+
\left[\langle{\bf k}_{AF}|Q_{33}|{\bf k}_{AF}\rangle\right]_{\mathrm c}\, ,
\end{aligned}
\end{equation}
where the subscripts ${\mathrm b}$ and ${\mathrm c}$ denote the bound-state and continuum contributions, respectively.

As in the CPT-even electromagnetic sector of the SME \cite{atm13},
as a consequence of the Lorentz symmetry violation introduced by the CFJ term, the ground state of the hydrogen atom no longer preserves its spherical symmetry and acquires a non-vanishing electric quadrupole moment.


We now evaluate the first term on the right-hand side of Eq.~(\ref{Q33decomp}), namely, the contribution arising from the bound-state sector. Using Eqs.~(\ref{WHI6}), (\ref{C1C2}), (\ref{EFUN}), and (\ref{QMO}), one obtains after some algebra
\begin{eqnarray}
\label{matri1}
\left[\left\langle {\bf {k}}_{AF}\right|{\bf{Q}}\left|{\bf {k}}_{AF}\right\rangle\right]_{\mathrm{b}}&=&-\frac{1024\left(a_{0}\right)^{4}}{15}e\left({\bf {k}}_{AF}\right)^{2}\nonumber \\
&
&\times\sum^{\infty}_{n=3}\sum^{n-3}_{t=0} \sum^{n-3}_{w=0}C_{3}\left(n,t,w\right)\nonumber \\
&
&\times\left(\begin{array}{ccc}
1 & 0 & 0\\
0 & 1 & 0\\
0 & 0 & -2
\end{array}\right)\   \,
\end{eqnarray}
where
\begin{eqnarray}
\label{C4}   
C_{3}\left(n,t,w\right)&=&\frac{n^{7}\left(n-3\right)!\left(n+2\right)!}{\left(1-n^{2}\right)\left(n+1\right)^{13}\left(n+1\right)^{w+t}}\nonumber\\
&
&\times\frac{\left(-1\right)^{t+w}2^{t+w}\left(w+6\right)}{\left(n-w-3\right)!\left(n-t-3\right)!t!w!} \ ; \nonumber\\
&
&n\geq 3 \ .
\end{eqnarray}

It should be emphasized that the series containing $C_{3}(n,t,w)$ in (\ref{C4}) is convergent, which can be  evaluated numerically. The resulting expression is
\begin{eqnarray}
\label{C42}   
\sum^{\infty}_{n=3}\sum^{n-3}_{t=0} \sum^{n-3}_{w=0}C_{3}\left(n,t,w\right)\approx -0.00601832 \ ,
\end{eqnarray}
which allows us to express that
\begin{eqnarray}
\label{matriQ2}    
\left[\left\langle {\bf {k}}_{AF}\right|{\bf{Q}}\left|{\bf {k}}_{AF}\right\rangle\right]_{\mathbf{b}}&\approx& \left(4.11\times 10^{-1}\right)e\left(a_{0}\right)^{4}\left({\bf {k}}_{AF}\right)^{2}\nonumber\\
&
&\times\left(\begin{array}{ccc}
1 & 0 & 0\\
0 & 1 & 0\\
0 & 0 & -2
\end{array}\right)\  \ .
\end{eqnarray}
Comparing Eq.~\eqref{matriQ2} with the analytical result in Eq.~\eqref{Qtensorfinal}, one concludes that the bound-state sector provides only a subleading portion of the induced quadrupole moment. Indeed, the discrete contribution is much smaller than the full analytical value, which shows that the dominant part of the effect is associated with the continuum spectrum.

We now turn to the continuum contribution. Using Eqs.~(\ref{WHI7}), (\ref{cont1}), \eqref{cont2}, \eqref{cont3}, (\ref{EFUN}), and (\ref{QMO}), and retaining only the non-vanishing term in Eq.~(\ref{WHI7}), namely the one proportional to $|p,2,0\rangle$, one obtains after some algebra
\begin{equation}
\begin{aligned}
\label{matriQcont}
\left[\left\langle {\bf k}_{AF}\right|{\bf Q}\left|{\bf k}_{AF}\right\rangle\right]_{\mathrm c}
&=
-\frac{2e^{3}\left({\bf k}_{AF}\right)^{2}}{15}
\int_{0}^{\infty}dp\,
\frac{{\cal I}_{2}(p)\,{\cal R}_{2}(p)}
{E_{1}^{(0)}-E_{p}^{(0)}}
\\
&\quad\times
\left(
\begin{array}{ccc}
1 & 0 & 0\\
0 & 1 & 0\\
0 & 0 & -2
\end{array}
\right),
\end{aligned}
\end{equation}
where
\begin{equation}
\label{I2def}
{\cal I}_{2}(p):=
\int_{0}^{\infty}dr\,r^{4}R_{10}(r)R_{p2}(r)\, .
\end{equation}
The explicit reduction of Eq.~\eqref{matriQcont} to a one-dimensional integral is presented in Appendix~\ref{app:continuum}. Here we quote only the final form for the $Q_{33}$ component. Introducing the dimensionless variable $x=a_{0}p$, one obtains
\begin{equation}
\label{matriQcont3}
\left[\left\langle {\bf k}_{AF}\right| Q_{33}\left|{\bf k}_{AF}\right\rangle\right]_{\mathrm c}
=
-\frac{8192}{15}\,
e\,a_{0}^{4}\left({\bf k}_{AF}\right)^{2}
{\cal J}_{\mathrm c},
\end{equation}
with
\begin{equation}
\label{Jcdef}
{\cal J}_{\mathrm c}
=
\int_{0}^{\infty}dx\,
\frac{x(4x^{2}+1)\exp\!\left[-\frac{4}{x}\arctan x\right]}
{(1+x^{2})^{7}\left(1-e^{-2\pi/x}\right)}.
\end{equation}
A numerical evaluation of Eq.~\eqref{Jcdef} yields
\begin{equation}
\label{Jcnum}
{\cal J}_{\mathrm c}\approx 0.00398768\, ,
\end{equation}
so that
\begin{equation}
\begin{aligned}
    \label{matriQcont4}
\left[\left\langle {\bf k}_{AF}\right|{\bf Q}\left|{\bf k}_{AF}\right\rangle\right]_{\mathrm c}
&\approx
1.0889\,
e\,a_{0}^{4}\left({\bf k}_{AF}\right)^{2}
\\&\times\left(
\begin{array}{ccc}
1 & 0 & 0\\
0 & 1 & 0\\
0 & 0 & -2
\end{array}
\right).
\end{aligned}
\end{equation}


Adding the discrete contribution in Eq.~(\ref{matriQ2}) to the continuum contribution in Eq.~(\ref{matriQcont4}), we obtain
\begin{equation}
\begin{aligned}
    \label{matriQtotalnum}
\left[\left\langle {\bf k}_{AF}\right|{\bf Q}\left|{\bf k}_{AF}\right\rangle\right]_{\mathrm b}
&+
\left[\left\langle {\bf k}_{AF}\right|{\bf Q}\left|{\bf k}_{AF}\right\rangle\right]_{\mathrm c}
\approx
1.4999\,
\\&\times e\,a_{0}^{4}\left({\bf k}_{AF}\right)^{2}
\left(
\begin{array}{ccc}
1 & 0 & 0\\
0 & 1 & 0\\
0 & 0 & -2
\end{array}
\right),
\end{aligned}
\end{equation}
which is in excellent agreement with the analytical result obtained through the Dalgarno--Lewis method, Eq.~(\ref{Qtensorfinal}). Therefore, the latter correctly reproduces the full spectral contribution, including both the bound-state and continuum sectors.

It is important to emphasize that the discrete contribution alone represents only a subleading part of the induced quadrupole moment, whereas the dominant contribution comes from the continuum sector. In the present case, the bound-state sector accounts for approximately $27.4\%$ of the total result, while the continuum sector accounts for about $72.6\%$. This reinforces a point already recognized in the literature, although not always emphasized in practical applications: a quantitatively reliable spectral treatment may require both the discrete and continuum sectors, since the latter can provide an essential contribution to the observable under consideration~\cite{Tanner1983,Schrader2005}. In this sense, the present result also agrees with the broader interpretation of the Dalgarno--Lewis approach as a method consistent with the full spectral content of the problem, rather than with the discrete bound-state sum alone~\cite{DalgarnoLewis,Pedersen2022}.

We thus conclude that Lorentz-symmetry breaking induces no electric dipole moment in the hydrogen ground state at order $\left({\bf k}_{AF}\right)^{2}$, but does generate a non-vanishing electric quadrupole moment. Moreover, the analytical result obtained through the Dalgarno--Lewis method, Eq.~\eqref{Qtensorfinal}, is fully consistent with the explicit spectral decomposition, namely the sum of the discrete contribution in Eq.~\eqref{matriQ2} and the continuum contribution in Eq.~\eqref{matriQcont4}. In particular, the dominant part of the effect comes from the continuum sector, while the bound-state contribution remains subleading. Having established the induced quadrupole tensor, we are now in position to investigate the interaction between two hydrogen atoms in their ground state.


\section{Quadrupole Atomic interaction}
\label{V}

It has been established that the background vector induces an electric quadrupole moment in the hydrogen atom when it is in its ground state. As a direct consequence, an effective interaction arises between two hydrogen atoms occupying the ground state.

It is well known that such atoms interact through Van der Waals forces. In the present framework, however, the situation is qualitatively distinct for two main reasons: the interaction is of quadrupolar nature, and it originates from the background vector, regarded as an external agent. In contrast, the Van der Waals force corresponds to a dipolar interaction mutually induced between the atoms.

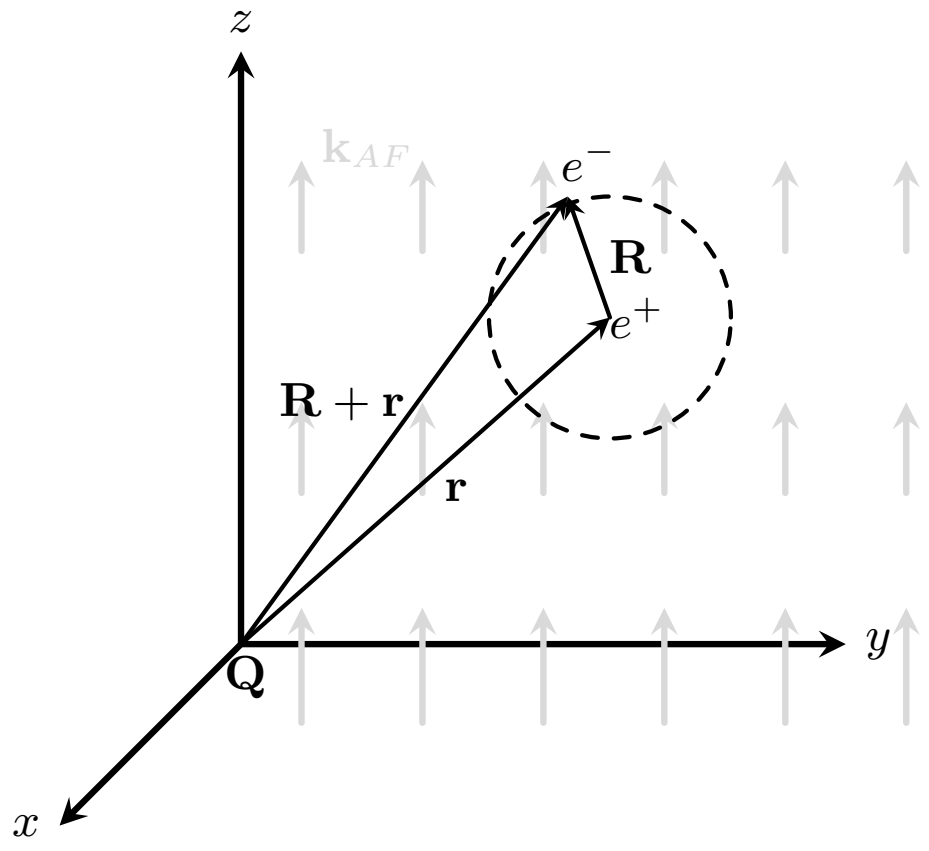
\begin{figure}[h]
    \centering
    \begin{tikzpicture}[scale=0.8, line cap=round, line join=round, >=stealth]

\coordinate (O) at (0,0);          
\coordinate (A) at (5,0);          
\coordinate (B) at (0,4.9);        
\coordinate (C) at (-1.5,-1.5);    

\coordinate (N) at (3.05,2.7);
\coordinate (E) at (2.7,3.7);

\draw[very thick,->] (O) -- (A) node[right] {$ y$};
\draw[very thick,->] (O) -- (B) node[above] {$ z$};
\draw[very thick,->] (O) -- (C) node[left] {$ x$};

\draw[very thick,->, gray!30] (0.5,3.25) -- (0.5,4.);
\node[right,text=gray!30] at (0.52,4.1) {$\mathbf{k}_{AF}$};

\draw[very thick,->, gray!30] (1.5,3.25) -- (1.5,4.);

\draw[very thick,->, gray!30] (2.5,3.25) -- (2.5,4.);

\draw[very thick,->, gray!30] (3.5,3.25) -- (3.5,4.);

\draw[very thick,->, gray!30] (4.5,3.25) -- (4.5,4.);

\draw[very thick,->, gray!30] (5.5,3.25) -- (5.5,4.);

\draw[very thick,->, gray!30] (0.5,1.25) -- (0.5,2.);

\draw[very thick,->, gray!30] (1.5,1.25) -- (1.5,2.);

\draw[very thick,->, gray!30] (2.5,1.25) -- (2.5,2.);

\draw[very thick,->, gray!30] (3.5,1.25) -- (3.5,2.);

\draw[very thick,->, gray!30] (4.5,1.25) -- (4.5,2.);

\draw[very thick,->, gray!30] (5.5,1.25) -- (5.5,2.);

\draw[very thick,->, gray!30] (0.5,-0.65) -- (0.5,0.3);

\draw[very thick,->, gray!30] (1.5,-0.65) -- (1.5,0.3);

\draw[very thick,->, gray!30] (2.5,-0.65) -- (2.5,0.3);

\draw[very thick,->, gray!30] (3.5,-0.65) -- (3.5,0.3);

\draw[very thick,->, gray!30] (4.5,-0.65) -- (4.5,0.3);

\draw[very thick,->, gray!30] (5.5,-0.65) -- (5.5,0.3);

\node[below left=1pt] at (0.4,0.09) {$\bf{Q}$};

\draw[dashed,thick] (N) circle [radius=1];

\draw[thick,->] (O) -- (N);   
\draw[thick,->] (N) -- (E);   
\draw[thick,->] (O) -- (E);   


\node[right] at (2.9,3.2) {$\mathbf{R}$};
\node[below] at (1.78,1.5) {$\mathbf{r}$};
\node[left]  at (1.5,2) {$\mathbf{R}+\mathbf{r}$};
\node[right] at (2.9,2.7) {$e^{+}$};
\node[right] at (2.5,4) {$e^{-}$};

\end{tikzpicture}
    \caption{Schematic representation of the geometric configuration adopted for the quadrupole--atom interaction.}
    \label{fig:intQdrupolo}
\end{figure}

In what follows, we analyze the interaction between two hydrogen atoms in the ground state, induced by Lorentz-symmetry violation at leading order in the background field. To this end, we consider the geometric configuration shown in Fig.~\ref{fig:intQdrupolo}, where the first nucleus is placed at the origin and the second is located at position ${\bf r}$. For the second atom, the electron position is taken as ${\bf r}+{\bf R}$, such that its displacement from the nucleus is ${\bf R}$. We restrict the discussion to the regime where the interatomic separation is much larger than the nuclear distance, which corresponds to the condition $\mid{\bf R}\mid \ll \mid{\bf r}\mid$.

Our goal is to compute the energy shift  of the second atom due to the quadrupole field generated by the first atom, denoted by $\Delta E_{(2)}^{Q}$. By symmetry, this energy shift is identical to that produced in the first atom by the quadrupole of the second. Accordingly, the total energy shift of the two-atom system is
\begin{equation}
\label{2DE2}
\Delta E^{Q} = 2 \Delta E_{(2)}^{Q}.
\end{equation}

The Hamiltonian of the second particle consists of the unperturbed part (\ref{HInp}), the correction term (\ref{HI}), and the quadrupole interaction produced by the first atom, all expressed in terms of the position operators ${\bf R}$. In addition, one should include the contributions describing the mutual interaction between the electrons and nuclei of both atoms. These latter terms give rise to the well-known Van der Waals interaction. In this work, however, we restrict our attention to the modifications arising from Lorentz-symmetry violation. The contributions from (\ref{HInp}) as well as from the perturbative correction (\ref{HI}) have already been discussed in the previous sections. We shall therefore concentrate on the quadrupole contribution \cite{Jackson},
\begin{eqnarray}
\label{2HYA4} 
\Delta H^{Q}_{(2)}&=&
\frac{e}{2|{{\bf R}+{\bf r}}|^{5}}\sum^{3}_{i,j=1}\left(R_{i}+r_{i}\right)\left(R_{j}+r_{j}\right)Q_{ij}\nonumber\\ 
&
&-\frac{e}{2|{{\bf r}}|^{5}}\sum^{3}_{i,j=1} r_{i}r_{j}Q_{ij} \ .
\end{eqnarray}

By employing Eq. \eqref{Qtensorfinal} and retaining only terms up to second order in $|{\bf R}|/|{\bf r}|$ (since $|{\bf R}|/|{\bf r}| \ll 1)$, one can express
\begin{eqnarray}
\label{2HYA9} 
\Delta H^{Q}_{(2)}&\cong &\frac{45}{8}\frac{e^{2}\left(a_{0}\right)^{4}\left({\bf {k}}_{AF}\right)^{2}}{ |{\bf r}|^{7}}\Biggl\{-\frac{1}{5}\left[|{\bf r}|^{2}-5\left({{\bf r}\cdot{\hat{z}}}\right)^{2}\right]\nonumber\\
&
&\times\Bigl[|{\bf R}|^{2}
+2\left({{\bf r}\cdot{\bf R}}\right)\Bigr]+\left[1-\frac{7\left({{\bf r}\cdot{\hat{z}}}\right)^{2}}{|{\bf r}|^{2}}\right]\left({{\bf r}\cdot{\bf R}}\right)^{2}\nonumber\\
&
&+\left[-\frac{2}{5}|{\bf r}|^{2}+|{\bf R}|^{2}+2\left({{\bf r}\cdot{\bf R}}\right)-\frac{7\left({{\bf r}\cdot{\bf R}}\right)^{2}}{|{\bf r}|^{2}}\right]\nonumber\\
&
&\times\left[2\left({{\bf r}\cdot{\hat{z}}}\right)\left({{\bf R}\cdot{\hat{z}}}\right)+\left({{\bf R}\cdot{\hat{z}}}\right)^{2}\right]\Biggr\} \ .
\end{eqnarray}

We now apply first-order Rayleigh-Schrödinger perturbation theory to express the energy correction of the second atom arising from the quadrupole Hamiltonian (\ref{2HYA9}), 
\begin{eqnarray}
\label{2HYA11}
\Delta E^{Q}_{(2)}&=&\left\langle {\bf {k}}_{AF}\right|\Delta H^{Q}_{(2)}\left|{\bf {k}}_{AF}\right\rangle\cr\cr
&\cong&\!\!\left\langle 1,0,0\right|\Delta H^{Q}_{(2)}\left|1,0,0\right\rangle\ .
\end{eqnarray}
In the second line, Eq. (\ref{EFUN}) has been employed, and the contributions arising from $\left|1,0,0\right\rangle^{(1)}$ were discarded, as they are of higher order in the background vector.

By substituting Eq. (\ref{2HYA9}) into (\ref{2HYA11}), making use of Eq. (\ref{2DE2}), and carrying out the corresponding calculations, the energy shift of the two-atom system due to the electric quadrupole interaction can be expressed as
\begin{eqnarray}
\label{Eint2H}
\Delta E^{Q}&\cong&-\frac{135}{4}\frac{e^{2}\left(a_{0}\right)^{8}\left({\bf {k}}_{AF}\right)^{2}}{ |{\bf r}|^{9}}\left[|{\bf r}|^{2}+7\left({{\bf r}\cdot{\hat{k}_{AF} }}\right)^{2}\right]\nonumber\\
&=&-\frac{135}{4}\frac{e^{2}\left(a_{0}\right)^{8}\left({\bf {k}}_{AF}\right)^{2}}{ |{\bf r}|^{7}}\left[1+7\cos^{2}(\theta)\right]  \ ,
\end{eqnarray}
where $\hat{k}_{AF}=\hat{z}$.

From the energy expression in Eq. (\ref{Eint2H}), one obtains the interaction force between the atoms,
\begin{eqnarray}
\label{2HYA18}
{\bf F}^{Q}&=&-{\bf \nabla}\left(\Delta E^{Q}\right) \nonumber\\
&=&-\frac{945}{4}\frac{e^{2}\left(a_{0}\right)^{8}\left({\bf {k}}_{AF}\right)^{2}}{ |{\bf r}|^{9}}\Biggl\{\left[1+9\frac{\left({{\bf r}\cdot{\hat{k}_{AF}}}\right)^{2}}{|{\bf r}|^{2}}\right]{\bf r}\nonumber\\
&
&-2\left({{\bf r}\cdot{\hat{k}_{AF}}}\right)\hat{k}_{AF}\Biggr\} \nonumber\\
&=&-\frac{945}{4}\frac{e^{2}\left(a_{0}\right)^{8}\left({\bf {k}}_{AF}\right)^{2}}{ |{\bf r}|^{8}}\Bigl[\left[1+9\cos^{2}(\theta)\right]{\hat{r}}\nonumber\\
&
&-2\cos(\theta)\hat{k}_{AF}\Bigr] \ .
\end{eqnarray}

\begin{figure}[h!]
    \centering
    \includegraphics[width=0.48\textwidth]{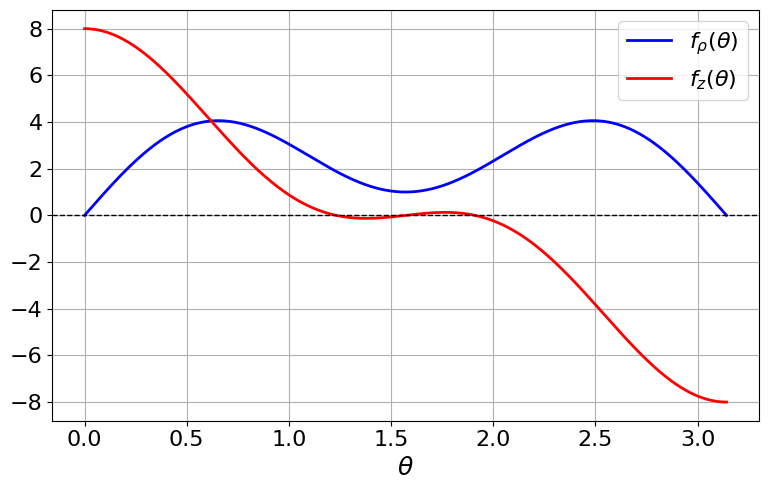}
    \caption{Pot for $f_{\rho}(\theta)$ and $f_{z}(\theta)$ in Eq. (\ref{frhoftheta})}.
    \label{figura1}
\end{figure}

The force (\ref{2HYA18}) contains both a radial component and a component along the background vector. In order to better understand the behavior of this force, it is convenient to express it in cylindrical coordinates $(\rho=\mid{\bf{r}}\mid\sin\theta)$ as follows:
\begin{eqnarray}
 \label{FCILI1}   
{\bf F}^{Q}=-\frac{945}{4}\frac{e^{2}\left(a_{0}\right)^{8}\left({\bf {k}}_{AF}\right)^{2}}{ |{\bf r}|^{8}}\Bigl[f_{\rho}\left(\theta\right){\hat{\rho}}+f_{z}\left(\theta\right){\hat{k}}_{AF}\Bigr] \ ,
\end{eqnarray}
where
\begin{eqnarray}
 \label{frhoftheta}
 f_{\rho}\left(\theta\right)&=&\left[1+9\cos^{2}(\theta)\right]\sin(\theta) \ ,  \nonumber\\ 
f_{z}\left(\theta\right)&=&\left[-1+9\cos^{2}(\theta)\right]\cos(\theta) \ ,
\end{eqnarray}
Figure~\ref{figura1} shows the functions $f_{\rho}(\theta)$ and $f_{z}(\theta)$.

From Fig. \ref{figura1}, it can be observed that
$f_{\rho}(\theta) > 0$ for all $0 < \theta < \pi$, the radial component of the force is always attractive. 
The axial component exhibits a more subtle angular dependence. 
In the intervals $0 < \theta < \arccos(1/3)$ and $\pi/2 < \theta < \pi - \arccos(1/3)$, one finds $f_{z}(\theta) > 0$. 
In these regions, the axial force component corresponds to an attractive contribution along the background direction. 
Conversely, in the intervals $\arccos(1/3) < \theta < \pi/2$ and $\pi - \arccos(1/3) < \theta < \pi$, one has $f_{z}(\theta) < 0$, implying that the axial force component is repulsive along the background axis. 
Additionally, for $\theta = 0$ and $\theta = \pi$, $f_{\rho}(\theta) = 0$, and the interaction force becomes purely axial. 
Similarly, for $\theta = \pi/2$, $\theta = \arccos(1/3)$, and $\theta = \pi - \arccos(1/3)$, one has $f_{z}(\theta) = 0$, and the interaction force  (\ref{FCILI1}) becomes purely radial.

Therefore, the interaction force (\ref{FCILI1}) is characterized by a short-range behavior scaling as $1/|{\bf r}|^{8}$, 
with a radial component that is always attractive, and an axial component that alternates between attractive 
and repulsive depending on the angular sector defined by $\theta$.

It is worthwhile to compare the interaction force given in Eq. (\ref{2HYA18}) 
with the Van der Waals force between two hydrogen atoms 
in their ground state. In particular, the non-dispersive contribution 
to the van der Waals force can be approximated as \cite{Cohen}
\begin{eqnarray}
\label{WAF}    
{\bf F}^{VW}\cong-36e^{2}\frac{\left(a_{0}\right)^{5}}{\mid{\bf{r}}\mid^{6}}{\hat{r}} \ .
\end{eqnarray}

For distances much larger than the Bohr radius $a_{0}$, 
where the results of Eqs. (\ref{2HYA18}) and (\ref{WAF}) hold, and adopting 
the overestimated value of $\mid{\bf{k}}_{AF}\mid$ given in Eq. (\ref{estimativa}), 
it becomes evident that the force in Eq. (\ref{2HYA18}) is negligible 
when compared to the Van der Waals force of Eq. (\ref{WAF}).

\begin{figure}[h!]
\centering
\includegraphics[width=0.46\textwidth]{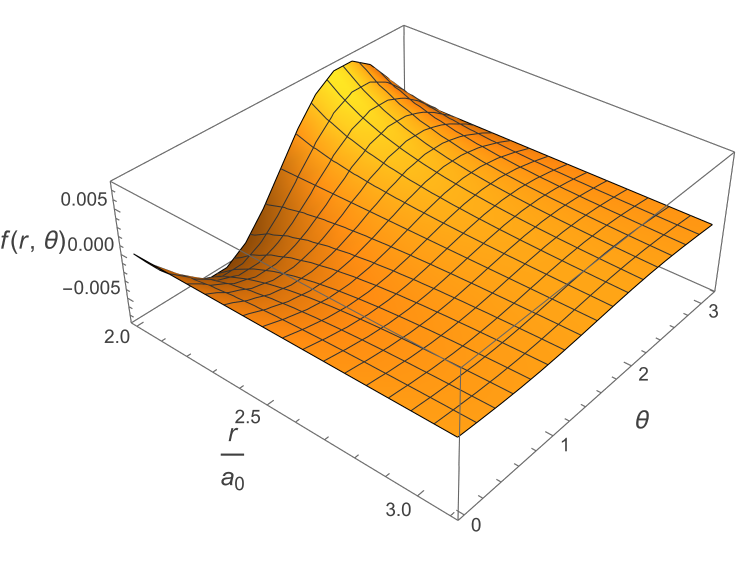}
\caption{plot for $f(r,\theta)$, which is defined by the torque (\ref{torque}) multiplied by $[(945/4)e^{2}\left(a_{0}\right)\left({\bf {k}}_{AF}\right)^{2}]^{-1}$.}
    \label{figura2}
\end{figure}

The interaction energy (\ref{Eint2H}) gives rise to another physical phenomenon up to second order in the background vector, namely the emergence of a torque on the system composed of the two atoms,
\begin{eqnarray}
\label{torque}
\tau^{Q}&=&-\frac{\partial\Delta E^{Q}}{\partial\theta}\nonumber\\
&=&-\frac{945}{4}\frac{e^{2}\left(a_{0}\right)^{8}\left({\bf {k}}_{AF}\right)^{2}}{ |{\bf r}|^{7}}\sin(2\theta) \ ,
\end{eqnarray}
in Fig. \ref{figura2}, it is shown the general behavior of the torque (\ref{torque}) as a function of $r=\mid{\bf{r}}\mid$ and $\theta$.

Equation (\ref{torque}) shows that the torque on the two atom system   vanishes for $\theta = 0$, $\pi/2$, $\pi$, and $\mid{\bf{k}}_{AF}\mid=0$, and reaches its maximum value at $\theta = \pi/4$. 

Let us employ the upper bound obtained in Eq.~(\ref{estimativa}) to estimate the order of magnitude of the torque given by Eq.~(\ref{torque}). 
Using a typical atomic separation, $\mid{\bf r}\mid \sim 2.4 \times 10^{-10}\;\mathrm{m}$ \cite{r1,r2}, 
the Bohr radius, $a_0 \sim 5.29177 \times 10^{-11}\;\mathrm{m}$, 
and the fundamental electronic charge, $q \sim 1.60217 \times 10^{-19}\;\mathrm{C}$, 
we obtain a torque of the order of
\[
\tau^{Q} \sim 10^{-33}\;\mathrm{N \cdot m} \ .
\]

This torque is very small compared to the torque sensitivities achieved in recent nanoscale experiments, which generally reach the range of $10^{-27}$ to $10^{-24}\;\mathrm{N \cdot m}$ \cite{Ahn2020,Kim2016}. 
Consequently, the predicted effect remains several orders of magnitude below current experimental capabilities and is effectively beyond the reach of direct measurement with present day techniques.

A similar study was carried out in 
Ref. \cite{atm13}, in which Lorentz-violating effects on the hydrogen atom were investigated within the nonbirefringent CPT-even sector of the SME. In that model, the tensor $(k_{F})_{\mu\nu\alpha\beta}$ is 
parametrized in terms of a single dimensionless background four-vector $v^{\mu}$, in contrast to the CPT-odd CFJ background $(k_{AF})^{\mu}$ considered here, which has dimensions of energy. Another difference is that in Ref. \cite{atm13} only the discrete bound-state spectrum was included in the perturbative calculation, whereas in the present analysis the continuum spectrum is also taken into account.

Similarly to the model (\ref{lagEm}), the Lorentz-violating background considered in Ref. \cite{atm13} breaks the spherical symmetry of the hydrogen ground state and induces a nonvanishing electric quadrupole moment, given by 
\begin{equation}
\left\langle{\bf{v}}\mid {\bf Q}\mid{\bf{v}} \right\rangle
=
-Q
\left(
\begin{array}{ccc}
1 & 0 & 0 \\
0 & 1 & 0 \\
0 & 0 & -2
\end{array}
\right),
Q \simeq 2.83 \times 10^{-2} e v^{2} a_{0}^{2}, \nonumber
\end{equation}
which exhibits a structure similar to that obtained in Eq. (\ref{matriQ2}). As a consequence, an anisotropic interaction between two hydrogen atoms also arises, leading to the torque \cite{atm13}
\begin{equation}
\label{Teven}
\tau_{even}^{Q}
=
\frac{315 Q e a_{0}^{4}}
{2 |{\bf r}|^{7}}
\sin(2\alpha) \ ,
\end{equation}
where $\alpha$ is the polar angle between the vectors ${\bf r}$ and ${\bf v}$. Using the estimate $|{\bf v}|\sim 10^{-4}$ obtained in Ref. \cite{atm13}, together with the same typical atomic separation, Bohr radius, and fundamental electronic charge adopted in the present analysis, the torque (\ref{Teven}) is of the order of $10^{-30}\ {\rm N\,m}$. This value is larger than the corresponding torque obtained in the present work;  nevertheless, it remains far beyond the reach of current experimental sensitivity.

\section{Conclusions}
\label{VI}

In this work, we investigated atomic effects in the ground state of the hydrogen atom within the CPT-odd electromagnetic sector of the SME, described by Carroll--Field--Jackiw electrodynamics, where Lorentz-symmetry breaking is induced by the background vector $\left(k_{AF}\right)^{\mu}$. Treating this background vector perturbatively up to second order, we employed Rayleigh--Schr\"odinger perturbation theory to determine the corrections to the ground-state energy and wave function. We showed that Lorentz-symmetry breaking induces no electric dipole moment at this order, but does generate a non-vanishing electric quadrupole moment in the hydrogen ground state.

The induced quadrupole moment was obtained analytically through the Dalgarno--Lewis method and independently compared with an explicit spectral calculation including both bound-state and continuum contributions. The agreement between these two approaches provides a nontrivial consistency check of the analysis. In particular, for the observable considered here, the continuum sector gives the dominant contribution, while the discrete bound-state sector provides only a subleading part of the total effect. This reinforces the importance of treating the Coulomb continuum with care in perturbative atomic calculations, especially when the discrete contribution alone is not quantitatively representative of the full result.

Having established the induced quadrupole tensor, we then derived the corresponding interaction between two hydrogen atoms in the ground state. In particular, we obtained the associated interaction energy, force, and spontaneous torque induced by the Lorentz-violating background. Although the estimated magnitude of the torque remains far below the sensitivity of present-day experimental techniques, the effect constitutes a nontrivial theoretical consequence of Lorentz-symmetry violation at the atomic scale.

Therefore, besides extending the analysis of Lorentz-violating atomic effects to the CPT-odd photon sector of the SME, the present work highlights, in a concrete physical problem, the quantitative relevance of continuum states in hydrogenic perturbation theory. We hope that these results may be useful both for future studies of Lorentz-violating systems and for a more precise understanding of spectral contributions in atomic observables.

\begin{acknowledgments}
For financial support L.H.C. Borges acknowledges support from CNPq and FAPEMIG under grant APQ-06536-24. D. M. Soares thanks to Coordenação de Aperfeiçoamento de Pessoal de Nível Superior – Brasil (CAPES) for financial support under grant No. 88887.113674/2025-00. F.A. Barone acknowledges CNPq under grant 313426/2021-0.
\end{acknowledgments}

\appendix
\section{Coulomb continuum radial wave functions}

For completeness, we present here an explicit representation for the regular Coulomb wave function appearing in the continuum radial states. It can be written as
\begin{equation}
\begin{aligned}
    F_l(\eta,\rho)
&=
C_l(\eta)\,\rho^{\,l+1}e^{-i\rho}\\&\times\,
{}_1F_1(l+1-i\eta,\,2l+2,\,2i\rho) \, ,
\end{aligned}
\end{equation}
with
\begin{equation}
C_l(\eta)
=
\frac{2^l e^{-\pi\eta/2}\,|\Gamma(l+1+i\eta)|}
{\Gamma(2l+2)} \, ,
\end{equation}
where ${}_1F_1(a,b,z)$ is the confluent hypergeometric function \cite{NIST,Gradshteyn}, defined by
\begin{equation}
{}_1F_1(a,b,z)
=
\sum_{n=0}^{\infty}
\frac{(a)_n}{(b)_n}\,
\frac{z^n}{n!},
\label{A3}
\end{equation}
with $(a)_n$ and $(b)_n$ denoting Pochhammer symbols,
\begin{align}
   (a)_n&=\frac{\Gamma(a+n)}{\Gamma(a)},\label{A41} \\
\qquad
(b)_n&=\frac{\Gamma(b+n)}{\Gamma(b)},\label{A42} \\
\qquad
(a)_0&=(b)_0=1.
\label{A43} 
\end{align}


\section{Reduction of the continuum contribution}
\label{app:continuum}

In this appendix, we present the reduction of Eq.~\eqref{matriQcont} to the one-dimensional integral quoted in Eq.~\eqref{Jcdef}. Starting from the continuum radial wave function for the channel $l=2$,
\begin{equation}
\label{app:Rp2}
R_{p2}(r)
=
\sqrt{\frac{2}{\pi}}\,
C_{2}(\eta)\,p^{3}r^{2}e^{-ipr}\,
{}_1F_1(3-i\eta,6,2ipr)\, ,
\end{equation}
with
\begin{equation}
\label{app:eta}
\eta=-\frac{1}{a_{0}p}\, ,
\end{equation}
and
\begin{equation}
\label{app:C2}
C_{2}(\eta)
=
\frac{e^{-\pi\eta/2}\,|\Gamma(3+i\eta)|}{30}\, ,
\end{equation}
we substitute Eq.~\eqref{app:Rp2} into the radial integrals
\begin{equation}
\label{app:R2def}
{\cal R}_{2}(p)
=
\int_{0}^{\infty}dr\,r^{3}R_{10}(r)R_{p2}(r)\, ,
\end{equation}
and
\begin{equation}
\label{app:I2def}
{\cal I}_{2}(p)
=
\int_{0}^{\infty}dr\,r^{4}R_{10}(r)R_{p2}(r)\, ,
\end{equation}
where
\begin{equation}
\label{app:R10}
R_{10}(r)=2a_{0}^{-3/2}e^{-r/a_{0}}\, .
\end{equation}
This gives
\begin{equation}
\label{app:R2raw}
\begin{aligned}
{\cal R}_{2}(p)
&=
2\sqrt{\frac{2}{\pi}}\,
a_{0}^{-3/2}C_{2}(\eta)p^{3}
\\
&\quad\times
\int_{0}^{\infty}dr\,r^{5}
e^{-(a_{0}^{-1}+ip)r}\\
&\quad\times\;{}_1F_1(3-i\eta,6,2ipr)\, ,
\end{aligned}
\end{equation}
and
\begin{equation}
\label{app:I2raw}
\begin{aligned}
{\cal I}_{2}(p)
&=
2\sqrt{\frac{2}{\pi}}\,
a_{0}^{-3/2}C_{2}(\eta)p^{3}
\\
&\quad\times
\int_{0}^{\infty}dr\,r^{6}
e^{-(a_{0}^{-1}+ip)r}\\
&\quad\times{}_1F_1(3-i\eta,6,2ipr)\, .
\end{aligned}
\end{equation}

Now we use the integral identity \cite{NIST,Gradshteyn}
\begin{equation}
\label{app:hypid}
\begin{aligned}
\int_{0}^{\infty}dr\,
r^{\nu-1}e^{-sr}\,
{}_1F_1(a;c;\beta r)
&=
\frac{\Gamma(\nu)}{s^{\nu}}
{}_2F_1\!\left(a,\nu;c;\frac{\beta}{s}\right),
\\
\Re(s)&>0\, .
\end{aligned}
\end{equation}
Defining
\begin{equation}
\label{app:defs}
a=3-i\eta\, ,
\qquad
s=a_{0}^{-1}+ip\, ,
\qquad
z=\frac{2ip}{a_{0}^{-1}+ip}\, ,
\end{equation}
Eqs.~\eqref{app:R2raw} and \eqref{app:I2raw} become
\begin{equation}
\label{app:R2hyp}
{\cal R}_{2}(p)
=
240\sqrt{\frac{2}{\pi a_{0}^{3}}}\,
C_{2}(\eta)p^{3}
s^{-6}\,
{}_2F_1(a,6;6;z)\, ,
\end{equation}
and
\begin{equation}
\label{app:I2hyp}
{\cal I}_{2}(p)
=
1440\sqrt{\frac{2}{\pi a_{0}^{3}}}\,
C_{2}(\eta)p^{3}
s^{-7}\,
{}_2F_1(a,7;6;z).
\end{equation}

The hypergeometric functions in Eqs.~\eqref{app:R2hyp} and \eqref{app:I2hyp} can be simplified by using \cite{NIST}
\begin{equation}
\label{app:2F1id1}
{}_2F_1(a,6;6;z)=(1-z)^{-a}\, ,
\end{equation}
and
\begin{equation}
\label{app:2F1id2}
{}_2F_1(a,7;6;z)
=
\frac{6+(a-6)z}{6(1-z)^{a+1}}\, .
\end{equation}
Since
\begin{equation}
\label{app:1minusz}
1-z=\frac{a_{0}^{-1}-ip}{a_{0}^{-1}+ip}\, ,
\end{equation}
one obtains
\begin{equation}
\label{app:R2final}
\begin{aligned}
{\cal R}_{2}(p)
&=
240\sqrt{\frac{2}{\pi}}\,
a_{0}^{-3/2}C_{2}(\eta)p^{3}
\\
&\quad\times
(a_{0}^{-1}+ip)^{-3-i\eta}
(a_{0}^{-1}-ip)^{-3+i\eta}\, ,
\end{aligned}
\end{equation}
and
\begin{equation}
\label{app:I2final}
\begin{aligned}
{\cal I}_{2}(p)
&=
960\sqrt{\frac{2}{\pi}}\,
a_{0}^{-5/2}C_{2}(\eta)p^{3}
\\
&\quad\times
(a_{0}^{-1}+ip)^{-4-i\eta}
(a_{0}^{-1}-ip)^{-4+i\eta}\, .
\end{aligned}
\end{equation}

Substituting Eqs.~\eqref{app:R2final} and \eqref{app:I2final} into Eq.~\eqref{matriQcont}, and taking the $Q_{33}$ component, we arrive at
\begin{equation}
\label{app:Q33raw}
\begin{aligned}
\left[\left\langle {\bf k}_{AF}\right|
Q_{33}
\left|{\bf k}_{AF}\right\rangle\right]_{\mathrm c}
&=
\frac{122880}{\pi}\,
e^{3}a_{0}^{-4}\left({\bf k}_{AF}\right)^{2}
\\
&\quad\times
\int_{0}^{\infty}dp\,
\frac{C_{2}(\eta)^{2}p^{6}}
{E_{1}^{(0)}-E_{p}^{(0)}}
\\
&\quad\times
(a_{0}^{-1}+ip)^{-7-2i\eta}
(a_{0}^{-1}-ip)^{-7+2i\eta}.
\end{aligned}
\end{equation}

Next, we introduce the dimensionless variable
\begin{equation}
\label{app:xdef}
x=a_{0}p\, .
\end{equation}
In terms of $x$, the normalization factor becomes
\begin{equation}
\label{app:C2sq}
C_{2}\!\left(-\frac{1}{x}\right)^{2}
=
\frac{\pi}{450}\,
\frac{(1+x^{-2})(4+x^{-2})}
{x\left(1-e^{-2\pi/x}\right)}\, ,
\end{equation}
while the complex factors combine into the real expression
\begin{equation}
\label{app:complexprod}
\begin{aligned}
&(a_{0}^{-1}+ip)^{-7-2i\eta}
(a_{0}^{-1}-ip)^{-7+2i\eta}
\\
&\qquad=
a_{0}^{14}(1+x^{2})^{-7}
\exp\!\left[-\frac{4}{x}\arctan x\right].
\end{aligned}
\end{equation}
Moreover,
\begin{equation}
\label{app:energydiff}
E_{1}^{(0)}-E_{p}^{(0)}
=
-\frac{e^{2}}{2a_{0}}(1+x^{2})\, .
\end{equation}
Using Eqs.~\eqref{app:C2sq}--\eqref{app:energydiff} in Eq.~\eqref{app:Q33raw}, one finally obtains
\begin{equation}
\label{app:Q33final}
\left[\left\langle {\bf k}_{AF}\right|
Q_{33}
\left|{\bf k}_{AF}\right\rangle\right]_{\mathrm c}
=
-\frac{8192}{15}\,
e\,a_{0}^{4}\left({\bf k}_{AF}\right)^{2}
{\cal J}_{\mathrm c}\, ,
\end{equation}
where
\begin{equation}
\label{app:Jc}
{\cal J}_{\mathrm c}
=
\int_{0}^{\infty}dx\,
\frac{x(4x^{2}+1)\exp\!\left[-\frac{4}{x}\arctan x\right]}
{(1+x^{2})^{7}\left(1-e^{-2\pi/x}\right)}.
\end{equation}
This is the one-dimensional integral quoted in Eq.~\eqref{Jcdef}.



\end{document}